\documentclass[11pt]{article}
\usepackage[hmargin=1in,vmargin=1in]{geometry}
\usepackage{hchang}
\usepackage{xspace}
\usepackage{multirow}
\usepackage[hyperref]{ntheorem}
\usepackage{cleveref}
\usepackage{thm-restate}
\usetikzlibrary{decorations.pathreplacing}

\nolinenumbers

\theoremseparator{.}
\theorembodyfont{\slshape}
\newtheorem{theorem}{Theorem}[section]
\newtheorem{lemma}[theorem]{Lemma}
\newtheorem{claim}[theorem]{Claim}
\newtheorem{observation}[theorem]{Observation}

\newtheorem{conjecture}[theorem]{Conjecture}

\theorembodyfont{\upshape}

\usepackage{booktabs}

\def\reals{\mathbb{R}}

\newcommand{\dist}{\mathrm{dist}}

\newcommand{\OO}{\tilde{O}}

\newcommand{\shadow}{\textrm{shadow}}
\newcommand{\Diameter}{\textsc{Diameter}\xspace}

\newcolumntype{L}{>{$}l<{$}}

\renewcommand{\arraystretch}{1.3}
\newcommand{\lev}{\Lambda_1}
\newcommand{\DG}{\text{DG}}
\newcommand{\CCC}{\mathcal{C}}

\newcounter{ctr}
\loop
 \stepcounter{ctr}
 \expandafter\edef\csname c\Alph{ctr}\endcsname{\noexpand\mathcal{\Alph{ctr}}}
\ifnum\thectr<26
\repeat

\title{On VC Dimension and Diameter Computation of Unit Cube Graphs}
\date{}
\author{Timothy M. Chan%
    \thanks{Siebel School of Computing and Data Science,
    University of Illinois at Urbana-Champaign. Email: tmc@illinois.edu.  Supported by NSF grant CCF-2224271.}
    \and
    Jie Gao%
    \thanks{Department of Computer Science, Rutgers University. Email: jg1555@rutgers.edu. Gao would like to acknowledge NSF support through CNS-2515159, IIS-2229876, DMS-2220271,  DMS-2311064, CCF-2208663, CCF-2118953.}
    \and
    Hung Le%
    \thanks{Manning CICS, UMass Amherst. Email: hungle@cs.umass.edu. Supported by NSF grants CCF-2517033 and CCF-2121952, NSF CAREER Award CCF-2237288, and a Google Faculty Research Award.}
    \and
    Da Wei Zheng%
    \thanks{Institute of Science and Technology Austria, Klosterneuburg, Austria. Work in this paper was started while at the Siebel School of Computing and Data Science, University of Illinois at Urbana-Champaign.
    This project has received funding from the Austrian Science Fund (FWF) grant  \href{https://www.doi.org/10.55776/I5982}{DOI 10.55776/I5982}. For open access purposes, the author has applied a CC BY public copyright license to any author-accepted manuscript version arising from this submission.}
}

\begin{document}
\maketitle

\begin{abstract}
   We show that radius-$r$ neighborhoods in unit cube graphs in 3D have VC dimension $2^{O(r)}$.
   We also construct a unit cube graph whose radius-$r$ neighborhoods have VC dimension $2^{\Omega(r)}$, matching the upper bound up to a constant factor in the exponent.
   This settles a conjecture by Chan, Chang, Gao, Kisfaludi-Bak, Le, and Zheng~\cite{3dpaper} in its strongest form.

   As a corollary of the new VC dimension bound, for every fixed integer $r \geq 1$, we obtain a truly subquadratic-time algorithm, with  running time $\Tilde{O}(n^{2-1/2^{O(r)}})$, for deciding whether the diameter of a given unit cube graph with $n$ vertices is at most $r$.
   For the case $r = 3$, we give a much faster algorithm that runs in $\Tilde{O}(n^{7/4})$ time, which also substantially improves upon the previous running time of  $\Tilde{O}(n^{2-1/13})$~\cite{3dpaper}.
\end{abstract}

\paragraph{AI Disclosure.}
ChatGPT 5.6-Sol provided the initial upper bound on the VC dimension, expressed as a tower function of the radius $r$, as well as the $2^{\Omega(r)}$ lower-bound construction. ChatGPT 6-Astra subsequently improved the upper bound to $2^{O(r)}$. The proofs of both the upper and lower bounds were rewritten and significantly simplified by the human authors. The algorithm for $r=3$ was developed entirely by the human authors, without AI assistance. ChatGPT was also used to proofread the manuscript and assisted in generating figures.

\section{Introduction}

Over the last few years,  there has been significant recent progress in understanding the fine-grained complexity of computing the diameter of geometric intersection graphs~\cite{Bringmann2022-me,duraj2023better,CGL24,ChanCGKLZ25,3dpaper,CCGKLZ26}. Specifically,  Bringmann, Kisfaludi-Bak, Künnemann, Nusser, Parsaeian~\cite{Bringmann2022-me} showed that for several interesting classes of intersection graphs, no truly subquadratic-time algorithm exists for computing the diameter under standard fine-grained complexity assumptions, even when the diameter is a constant or $O(\log n)$. (Some of these assumptions were recently broken; we will briefly discuss their implications at the end of this section.) On the other hand, Chan \etal~\cite{ChanCGKLZ25} gave algorithms for computing the exact diameter of unit disks and arbitrary axis-aligned squares; the running time is truly subquadratic regardless of the diameter.

A recent pair of papers~\cite{3dpaper,CCGKLZ26} explores the complexity landscape of computing diameter for geometric intersection graphs in much more detail. They obtained dozens of results; see Table 1 in both papers~\cite{3dpaper,CCGKLZ26}, both upper and lower bounds. A high-level takeaway is that the complexity of diameter computation depends on object types (unit disks, spheres, squares, hypercubes, etc.), the true diameter of the intersection graphs, and the objects' intersection patterns (general position or degenerate intersection).

A particularly interesting case is unit spheres vs. (axis-parallel) unit cubes in 3D. On \EMPH{the plane}, as mentioned above, the diameter of (the geometric intersection graph of) unit disks and (unit) squares can be computed in truly sub-quadratic time. For their 3D counterparts, when the diameter is $\Omega(\log n)$, Bringmann \etal~\cite{Bringmann2022-me} showed that computing the diameter is truly subquadratic hard for both types of objects.  However,  Chan \etal~\cite{3dpaper} showed that their complexities diverge when the diameter is small. Specifically, for unit spheres, $\Diameter$-3, namely deciding if the diameter is at most 3, is hard under the OV conjecture~\cite{3dpaper}. However, for unit cubes, they gave a truly sub-quadratic algorithm for $\Diameter$-3 that runs in $\OO(n^{2-1/13})$ time.  They conjectured that the truly subquadratic-time algorithm extends to any constant diameter for unit cubes, and one way to prove this conjecture is to bound the VC dimension of the $r$-neighborhoods.

\begin{conjecture}[Conjecture 1.4 \cite{3dpaper}]\label{conj:VC-bound} For any $r\geq 0$, let $N^{r}[v]$ denote the $r$-neighborhood of~$v$ in a graph $G= (V,E)$. Then there exists a function $f$ such that if $G$ is the intersection graph of unit cubes, the VC dimension of $(V, \{N^{r}[v]\}_{v\in V})$ is at most $f(r)$.
\end{conjecture}

 Conjecture~\ref{conj:VC-bound} asks to show that for a constant radius $r$, the VC dimension of $(V, \{N^{r}[v]\}_{v\in V})$ is also a constant. By a known technique~\cite{ChanCGKLZ25}, if the VC dimension bound is $f(r)$, then $\Diameter$-$r$ for unit cubes can be decided in time $\OO(n^{2-1/O(f(r))})$. We note that bounding the VC dimension is not the only known approach to achieving truly sub-quadratic running time~\cite{3dpaper,CCGKLZ26}. However, it points to structural understanding of the intersection graphs of unit cubes, which could be useful for other problems as well.

A key difficulty in proving Conjecture~\ref{conj:VC-bound} is that known techniques for bounding VC dimensions of graphs~\cite{Li2019-li,le2023vc,CGL24,CCGKLZ26,3dpaper} do not seem to apply. Techniques for intersection graphs on the plane~\cite{CGL24,CCGKLZ26} and planar graphs~\cite{Li2019-li} rely heavily on planarity. The technique for minor-excluded graphs~\cite{le2023vc} builds a large clique minor from pairs of points in a large shattered set. Such techniques are not applicable to geometric intersection graphs of objects in 3D or above.  In their paper, Chan \etal~\cite{3dpaper} prove Conjecture~\ref{conj:VC-bound} for $r=3$ by case analysis. However, when $r = 4$, the number of cases grows significantly, and there are difficult cases where the proof technique does not seem to apply.

\subsection{Our results}

Our main result is a resolution of Conjecture~\ref{conj:VC-bound} in its strongest form: we provide an upper bound of $2^{O(r)}$ on the VC dimension, and construct a unit cube graph where the VC dimension of $r$-neighborhoods is $2^{\Omega(r)}$.

To prove the upper bound on the VC dimension, we first establish a VC dimension bound for reachability in layered graphs defined by dominance relations, using induction on the number of layers.
The key idea is to replace the last two edges of a path by a single dominance test against an auxiliary point.
Such a replacement may introduce incorrect paths, but by taking suitable constant fraction subsets of the points, we can ensure that we retain a constant fraction of vertices in the last layer.
This allows us to express the reachability as unions of constantly many set systems with one fewer layer, which gives an exponential bound by induction. The result for unit cube graphs then follows by partitioning space using a unit grid and reducing paths along fixed sequences of grid cells to the dominance problem.

\begin{theorem}\label{thm:main-cubeUB}
The VC dimension of $r$-neighborhoods in unit cube graphs is at most $2^{O(r)}$.
\end{theorem}

We also supply a family of unit cube graphs %
where the distance $r/2$ balls can shatter a set  $X$ of $2^{\Omega(r)}$ vertices, demonstrating that the VC-dimension of $2^{\Theta(r)}$ is essentially tight for unit cube graphs. The construction uses a layered graph with the first layer with cubes corresponding to all subsets of $X$ and the last layer with cubes corresponding to elements in $X$. There are a total of $r/2+1$ layers. Cubes in layers more than one apart are not connected. The $r/2$ neighborhood of a cube of the first layer, labeled with a subset $A\subseteq X$, will include only the cubes for vertices in $A$. These are the only paths possible from the first layer to the last layer. The construction is explicit.

\begin{theorem}\label{thm:main-cubeLB}
There exists a geometric intersection graph of unit cubes with $r$-neighborhoods that has VC dimension of $2^{\Omega(r)}$.
\end{theorem}

As we remarked above, \Cref{thm:main-cubeUB} implies an algorithm with running time $\OO(n^{2-1/2^{O(r)}})$ for $\Diameter$-$r$. For the basic case of $r = 3$, this running time is barely subquadratic due to the hidden constant behind big-$O$ in $2^{O(r)}$ upper bound. Our next result is a faster algorithm for  $\Diameter$-$3$ that runs in  $\OO(n^{7/4})$ time. Our algorithm improves upon the $\OO(n^{2-1/13})$-time algorithm for the same problem by~\cite{3dpaper}.

\begin{restatable}{theorem}{UnitCubeDiameterThree}\label{thm:diam3}
Given the intersection graph $G$ of $n$ unit cubes, we can decide whether
the diameter of $G$ is at most $3$ in $\OO(n^{7/4})$ time.
\end{restatable}
In our proof, we actually solve a slightly more general problem: Given point sets $S,P,Q,T$ in $\R^3$ of size $O(n)$, with
$S\subset (0,1)^3$ (say), for each $s\in S$, we give an $\OO(n^{7/4})$ time algorithm to decide if there exists $t\in T$ and a pair $(p,q)\in P\times Q$ such that
$\|s-p\|_\infty,\|p-q\|_\infty,\|q-t\|_\infty\le 1$.  The main idea is to decompose the cube containing $S$ into a non-uniform axis-aligned grid and use it to further reduce the problem to orthogonal range searching.

\paragraph{Concurrent work.~} Recently, on November 4, 2026, Zhang~\cite{Z26} posted a resolution of Conjecture~\ref{conj:VC-bound} with a VC dimension upper bound $2^{2^{O(r)}}$ and $\Omega(r^3)$ lower bound. Their upper-bound proof resembles the (complicated) proof of the doubly exponential VC dimension bound we obtained from ChatGPT 5.6-Sol in July.
We already significantly simplified the doubly exponential proof (to 2+ pages) by August 21, and continued work on obtaining the asymptotically optimal bound in \Cref{thm:main-cubeUB} and \Cref{thm:main-cubeLB}, as presented in this paper.

\paragraph{On Fine-Grained Complexity Hypotheses}
Recently, several fine-grained complexity hypotheses have been disproved, including ETH~\cite{O26ETH}, APSP and
3-SUM~\cite{AW26}. Some of these hypotheses were used to prove conditional lower bounds for computing diameter of geometric intersection graphs~\cite{Bringmann2022-me,3dpaper,CCGKLZ26}. It is unclear what implications these breakthroughs have for diameter computation. The subquadratic hardness for unit cube and unit sphere graphs in this paper is conditional on the Orthogonal Vectors Hypothesis (OV), which remains open as of the time of this paper.

\section{Preliminaries}
Given a set $V$ of $n$ points in $\mathbb{R}^3$, join two distinct points $p$ and $q$ with an edge if and only if the $\ell_{\infty}$ distance between $p, q$ is at most $1$. Such a graph is called a \EMPH{unit cube graph} $G = (V, E)$. Equivalently, if we place an axis-parallel unit cube centered at each point, $G$ is the geometric intersection graph of these unit cubes. Here all graphs are unweighted, i.e., all edges have weight of $1$.
For a vertex $v\in V$ and an integer $r\ge 0$, the
\EMPH{$r$-neighborhood} of $v$ is \EMPH{$N^r[v]:=\{w\in V:\dist_G(v,w)\le r\}$} where $\dist_G(v, w)$ denotes the length of the shortest path from $v$ to $w$, or infinity if no path exists.

A set $X$ is \EMPH{shattered} by a family of sets $\cS\subseteq2^{U}$ if, for every $A\subseteq X$, there is a set $S\in \cS$ satisfying $S\cap X = A$.
The \EMPH{VC-dimension} of the set system $(U, \cS)$ is the size of the largest subset $X\subseteq U$ that can be shattered by $\cS$.

\section{Upper Bound on the VC-Dimension of 3D Unit-Cube Graphs}

In this section, we prove that the family of $r$-neighborhoods in a unit cube graph have VC dimension at most $2^{O(r)}$. We first give a corresponding bound for reachability in graphs defined by dominance relations, and reduce the unit cube problem to this setting afterwards.

A \EMPH{generalized dominance relation} is a relation $\prec$ where
$u\prec v$ iff $u \prec_x v$ and $u\prec_y v$ and $u\prec_z v$ for some $\prec_{x}\in \{<_x, >_x\}$ and $\prec_{y}\in \{<_y,>_y\}$
and $\prec_{z}\in \{<_z,>_z\}$.
If $u\prec v$, we say that $u$ is \EMPH{$\prec$-dominated by} $v$.
The \EMPH{standard dominance relation} uses $<$ in all three
coordinates (in this case, we simply say that $u$ is \EMPH{dominated} by $v$).

Let $P$ be a set of $n$ points in $\R^3$.
For simplicity, we assume all point sets discussed are in general position. This assumption can be removed by suitable tie-breaking.
Let $\DG_\prec(P)$ be the \EMPH{Delaunay graph} with respect to
$\prec$,  i.e., the vertex set is $P$,
and we place an edge between $p,p'\in P$ iff there exists a point $q\in\R^3$ that is $\prec$-dominated by $p$ and $p'$ but no other points of $P$.
We will use the fact that $\DG_\prec(P)$ is sparse.
In fact, $\DG_{\prec}(P)$ is planar following the maxima staircase polyhedron construction of Felsner and Kappes~\cite{FelsnerK08}.

\begin{figure}
    \centering
    \includegraphics[width=\textwidth]{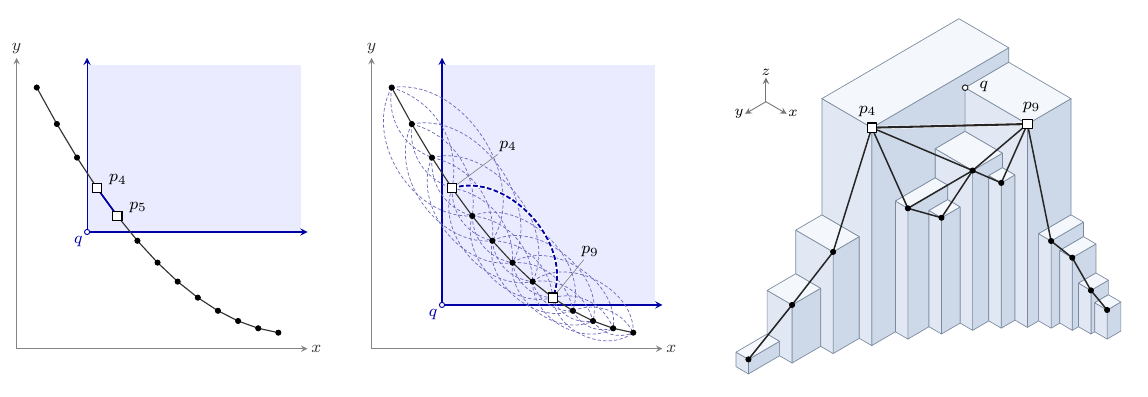}
    \caption{(Left) A 2D Delaunay graph $\DG_\prec(P)$ with respect to standard dominance. Point $q$ is dominated by no points other than $p_4$ and $p_5$. It is a witness to the edge between $p_4$ and $p_5$. (Middle) An illustration of $\DG_{6, \prec}(P)$ and a point $q$ that witnesses the edge between $p_4$ and $p_9$ as it is dominated by $p_4$, $p_9$ and four other points of $P$. (Right) An illustration of the 3D skyline and 3D Delaunay graph for a point set with respect to standard dominance. The point $q$ witnesses the edge between $p_4$ and $p_9$.}
    \label{fig:delaunay}
\end{figure}

More generally, let $\DG_{c,\prec}(P)$ be the \EMPH{order-$c$ Delaunay graph} where the vertex set is $P$, and we place an edge between $p,p'\in P$ iff there exists a point $q\in\R^3$ that is $\prec$-dominated by $p$ and $p'$ and at most $c-2$ other points of $P$.
See \Cref{fig:delaunay} for illustrations of $\DG_\prec (P)$ and $\DG_{6,\prec}(P)$.
We will use the fact that the graph $\DG_{c,\prec}(P)$ for any constant $c$ is sparse.
This is related to the \emph{$(\le c)$-level} for 3D dominance, which is known to have linear complexity (see, e.g. \cite{Chan12}).
This edge bound can be proven in many ways (e.g. by a line sweep argument or by Clarkson and Shor sampling~\cite{ClarksonS89}). For completeness, we give a short proof here.
\begin{lemma}\label{prop:sparseDG}
For every integer $c\ge 2$, the graph
$\DG_{c,\prec}(P)$ has $O(cn)$ edges.
\end{lemma}

\begin{proof}
Compute a random sample $R$ by keeping each point of $P$ independently with probability $1/c$. For each edge of $\DG_{c,\prec}(P)$, consider the orthant that defines the edge. With probability at least
$c^{-2}(1-1/c)^{c-2}=\Omega(c^{-2})$, both endpoints are in the sample and all other points in the orthant are avoided by the sample.
The edge then belongs to $\DG_\prec(R)$.
By linearity of expectation and the sparsity of the ordinary dominance Delaunay graph,
$ \Omega(c^{-2})\,|E(\DG_{c,\prec}(P))|
  \le \mathbb E\bigl[|E(\DG_\prec(R))|\bigr]
  = O(\mathbb E[|R|]) = O(n/c)$.
Thus $\DG_{c,\prec}(P)$ has $O(cn)$ edges.
\end{proof}

Let $V_1,\ldots,V_r$ be $r$ disjoint point sets in $\R^3$.
Let $G$ be the DAG with vertex set $V_1\cup\cdots\cup V_r$ and edges from $u\in V_j$
to $v\in V_{j+1}$ whenever $u\prec^{(j)} v$ for some generalized dominance
relation $\prec^{(j)}$.
For each point $v$, define \EMPH{$S(v)=\{p\in V_r: v\leadsto_G p\}$}
where $v\leadsto_G p$ means that $G$ contains a directed path from $v$ to $p$, possibly of length zero.

\begin{theorem}\label{thm:dominanceUB}
$(V_r,\{S(v)\}_{v\in V_1})$ has VC dimension at most $d_r=2^{O(r)}$.
\end{theorem}

We proceed by induction on $r$. For $r=1$ the reachable sets are singletons, and for $r=2$ they are orthants and have constant VC dimension. Thus we proceed with the assumption $r\ge 3$.
Let $P$ be a subset of $V_r$ of size more than $d_r$, for some $d_r$ to be defined later.
We will show that not all subsets of $P$ appear in $\{S(v)\cap P\}_{v\in V_1}$.
To do so, we will replace the last two edges of a path by one dominance test against a new vertex and apply induction.
We consider a sequence of sets %
$P \supseteq P^* \supseteq P^{**} \supseteq P^{***}$,
with each set keeping a constant fraction of the points from the previous set. These sets serve the following purpose:
\begin{itemize}
    \item $P^*$: \emph{Decomposition into boxes.}
    We choose $P^*$ as a large independent set of vertices of bounded
    degree in the dominance Delaunay graph of $P$. For each $p\in P^*$,
    the region dominated by $p$ and by no other point of $P$ can then
    be decomposed into $O(1)$ boxes.

    \item $P^{**}$: \emph{A constant number of candidates.}
    For each box, we choose three representative points, one maximizing
    each coordinate, and use the maximum in each coordinate to define
    an artificial point. We then choose $P^{**}$ as a large independent
    set in a union of Delaunay graphs on the representative points.
    This ensures that, for each box index, every vertex $u\in V_{r-2}$
    satisfying $S(u)\cap P\subseteq P^{**}$ is dominated by at most
    six artificial points associated with $P^{**}$.

    \item $P^{***}$: \emph{At most one candidate.}
    We choose $P^{***}$ as a large independent set in a union of
    order-$6$ Delaunay graphs on the artificial points.
    This ensures that, for each box index, every vertex $u\in V_{r-2}$
    satisfying $S(u)\cap P\subseteq P^{***}$ is dominated by at most
    one artificial point associated with $P^{***}$.
\end{itemize}

\paragraph{Choosing $P^*$}
Find an independent set $P^*$ in the graph $\DG_{\prec^{(r-1)}}(P)$ with $|P^*|=\Omega(|P|)$, under
the constraint that every point of $P^*$
has degree at most a constant in $\DG_{\prec^{(r-1)}}(P)$ since at least a constant fraction of the points
satisfy this constraint by the sparsity of the graph.

\begin{figure}
    \centering
    \includegraphics[width=\textwidth]{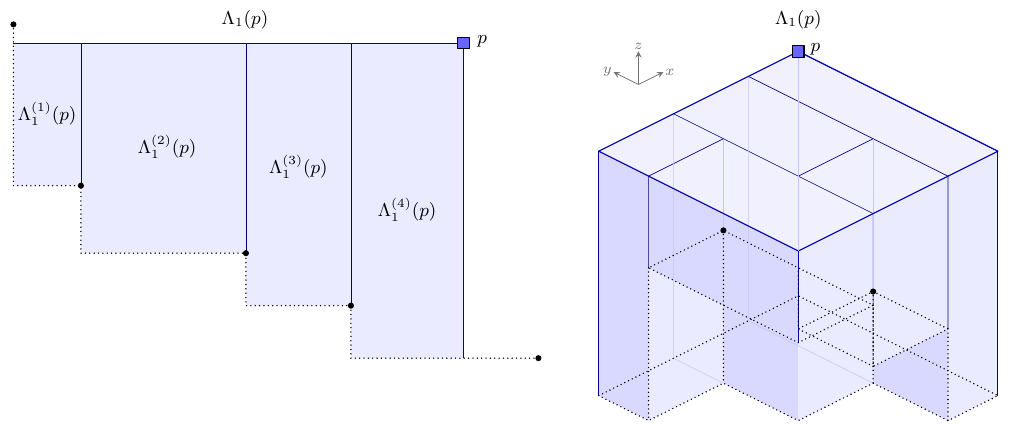}
    \caption{(Left) A 2D illustration of the 1-level cell $\Lambda_1(p)$. The shaded cell is an orthogonal polygon that can be decomposed into boxes $\Lambda_1^{(1)}(p), \dots, \Lambda_1^{(4)}(p)$. (Right) A 3D illustration of the 1-level cell $\Lambda_1(p)$ and one possible decomposition into boxes.}
    \label{fig:1level}
\end{figure}

Define the \EMPH{1-level cell $\lev(p)$} as
\EMPH{$\{q\in\R^3: \mbox{$q$ is $\prec^{(r-1)}$-dominated by $p$ but no other points of $P$}\}$}.
Each such cell $\lev(p)$ is an orthogonal polyhedron, with complexity linear in the degree of $p$ in $\DG_{\prec^{(r-1)}}(P)$ (see \Cref{fig:1level} for an illustration).
For $p\in P^*$, we can decompose $\lev(p)$ into at most $c$ boxes for a constant $c$.
Let \EMPH{$\lev^{(i)}(p)$} be the $i$-th box of $\lev(p)$ for each $i\in [c]$.
It suffices to focus on points of $V_{r-1}$ in 1-level cells:

\begin{observation} \label{obs0}
If  $q\in V_{r-1}$ and $S(q)\cap P\subseteq P^*$ and $q\prec^{(r-1)} p\in P^*$,
then $q\in \lev(p)$.
\end{observation}

\begin{proof} If not, $q\prec^{(r-1)} p'$ for some $p'\in P\setminus \{p\}$,
and by independence of $P^*$, $q\prec^{(r-1)}p''$ for some $p''\in P\setminus P^*$, implying that
$S(q)\cap P$ contains a point $p''$ not in $P^*$, a contradiction.
\end{proof}

Without loss of generality, assume $\prec^{(r-2)}$ is the standard dominance relation.
For each $i\in [c]$ and $\xi\in\{x,y,z\}$, let \EMPH{$\mu^{(i,\xi)}(p)$} be the point $q\in V_{r-1}\cap\lev^{(i)}(p)$
with the maximum $\xi$-coordinate, where we omit indices $i$ that have no points of $V_{r-1}$.
Let \EMPH{$\sigma^{(i)}(p)$} be a new point with coordinates $(\mu^{(i,x)}(p).x,\allowbreak\ \mu^{(i,y)}(p).y,\allowbreak\ \mu^{(i,z)}(p).z)$, which lies in the box $\lev^{(i)}(p)$.

We would like to replace a path $u\prec^{(r-2)}q\prec^{(r-1)}p$ through
$q\in V_{r-1}\cap\lev^{(i)}(p)$ by the single condition
$u\prec^{(r-2)}\sigma^{(i)}(p)$. Every such path satisfies the dominance test.
However, the converse can fail because the three maxima may be attained
by different points. Thus $\sigma^{(i)}(p)$ may dominate $u$ even though
no single point in $V_{r-1}\cap\lev^{(i)}(p)$ dominates $u$.

\paragraph{Choosing $P^{**}$}
To handle this, we find an independent set $P^{**}$ in the graph \EMPH{$H^*$} with edges
\[\text{\EMPH{$\{pp': p,p'\in P^*,\ \mu^{(i,\xi)}(p)\mu^{(i,\xi)}(p')\in
E(\DG_\prec(\mu^{(i,\xi)}(P^*)))\ \text{for some}\ i\in [c],\ \xi\in\{x,y,z\}\}$}.}\]
$|P^{**}|=\Omega(|P^*|)$ as $H^*$ is the union of $3c$ sparse graphs and has constant average degree.

\begin{observation} \label{obs1}
If $u\in V_{r-2}$ and $S(u)\cap P\subseteq P^{**}$, then
$u$ is dominated by at most 6 points of $\sigma^{(i)}(P^{**})$ for each $i\in [c]$.
\end{observation}

\begin{proof}
First note that $u$ is dominated by at most 1 point in $\mu^{(i,\xi)}(P^{**})$ for each fixed $i$ and each fixed $\xi\in\{x,y,z\}$:
if not, $u$ would be dominated by $\mu^{(i,\xi)}(p')$ for some $p'\in P^*\setminus P^{**}$ by independence of $P^{**}$; but then $u\prec^{(r-2)} \mu^{(i,\xi)}(p')\prec^{(r-1)} p'$ and so $S(u)\cap P$ contains a point $p'$ not in $P^{**}$, a contradiction.

Now, suppose $u$ is dominated by a point $\sigma^{(i)}(p)$ with $p\in P^{**}$.
Let \EMPH{$\tau^{(i,\xi)}(p)$} be the point with the minimum $\xi$-coordinate in the box $\lev^{(i)}(p)$.
\begin{itemize}
\item {\sc Case 1:} $u.x < \tau^{(i,x)}(p).x$ and $u.y < \tau^{(i,y)}(p).y$.
Then $u$ is dominated by $\mu^{(i,z)}(p)$ in $x$ and $y$ as well as in $z$ (since
$\mu^{(i,z)}(p)$ has the same $z$-coordinate as $\sigma^{(i)}(p)$).  As noted, there can be at most 1 candidate for~$p$.
\item {\sc Case 2:} $u.x > \tau^{(i,x)}(p).x$ and $u.y > \tau^{(i,y)}(p).y$.
Then the vertical line at $(u.x,u.y)$ intersects the box $\lev^{(i)}(p)$, but a vertical line intersects at most one 1-level cell $\lev(p)$.  So, there is at most 1 candidate for $p$.
\end{itemize}
All 4 other cases are symmetric, by permuting $x,y,z$ (when comparing the 3 coordinates of $u$ and $(\tau^{(i,x)}(p).x,\tau^{(i,y)}(p).y,\tau^{(i,z)}(p).z)$, we must have at least 2 $<$'s or 2 $>$'s).
\end{proof}
\paragraph{Choosing $P^{***}$}
Finally, find an independent set $P^{***}$ in the graph \EMPH{$H^{**}$} with the edges
\[\text{\EMPH{$\{pp': p,p'\in P^{**},\ \sigma^{(i)}(p)\sigma^{(i)}(p')\in E(\DG_{6,\prec}(\sigma^{(i)}(P^{**})))\ \text{for some}\ i\in [c]\}$}}.\]
$|P^{***}|=\Omega(|P^{**}|)$
since $H^{**}$ is the union of $c$ sparse graphs $\DG_{6,\prec}(\sigma^{(i)}(P^{**}))$ and is thus also sparse.  By independence of $P^{***}$ and Observation~\ref{obs1},
we immediately have the following:

\begin{observation} \label{obs2}
If $u\in V_{r-2}$ and $S(u)\cap P\subseteq P^{***}$, then
$u$ is dominated by at most 1 point of $\sigma^{(i)}(P^{***})$ for each $i\in [c]$.
\end{observation}

\begin{proof}
Fix $i\in[c]$. Since $S(u)\cap P\subseteq P^{***}\subseteq P^{**}$,
Observation~\ref{obs1} implies that $u$ is dominated by at most $6$ points of
$\sigma^{(i)}(P^{**})$. If two of these were $\sigma^{(i)}(p)$ and
$\sigma^{(i)}(p')$ for distinct $p,p'\in P^{***}$, then $u$ would
witness an edge between them in $\DG_{6,\prec}(\sigma^{(i)}(P^{**}))$.
Hence $pp'\in E(H^{**})$, contradicting the independence of $P^{***}$.
\end{proof}

For $i\in [c]$,
we say that $u\in V_{r-2}$ is \EMPH{$i$-relevant} iff
there exists some $p'\in S(u)\cap P^{***}$ such that
$u\prec^{(r-2)}\sigma^{(i)}(p')$.
Thus $u$ is $i$-relevant when at least one point that it is dominated by represents a reachable vertex of $V_r$.
For each $i\in [c]$ and $v\in V_1$, we define the following set:
\[\text{\EMPH{$S^{(i)}(v):=\{p\in P^{***}: v\leadsto_G u \prec^{(r-2)} \sigma^{(i)}(p)\ \text{for some $i$-relevant $u\in V_{r-2}$}\}$}}.\]

\begin{observation} \label{obs3}
If $v\in V_1$ and $S(v)\cap P\subseteq P^{***}$, then
$S(v)\cap P = \bigcup_{i\in[c]} S^{(i)}(v)$.
\end{observation}

\begin{proof}
Suppose $p\in S(v)\cap P$.  Then $p\in P^{***}$, and $v\leadsto_G u\prec^{(r-2)} q\prec^{(r-1)} p$ for
some $u\in V_{r-2}$ and $q\in V_{r-1}\cap \lev^{(i)}(p)$ for some $i\in [c]$ by Observation~\ref{obs0}.  Then $u\prec^{(r-2)} \sigma^{(i)}(p)$, and in particular, $u$ is $i$-relevant.  So, $p\in S^{(i)}(v)$.

Conversely, suppose $p\in S^{(i)}(v)$.  Then $p\in P^{***}$, and $v\leadsto_G u \prec^{(r-2)} \sigma^{(i)}(p)$
for some $i$-relevant $u\in V_{r-2}$.
By relevance, $u\prec^{(r-2)} \sigma^{(i)}(p')$ for some $p'\in S(u)\cap P^{***}$.
By Observation~\ref{obs2}, $p'=p$.  So, $p\in S(u)$, implying $p\in S(v)$.
\end{proof}

For each $i\in[c]$, the set system $(P^{***}, \{S^{(i)}(v)\}_{v\in V_1})$ has VC dimension at most $d_{r-1}$
by applying induction to the $r-1$ point sets $V_1,\ldots,V_{r-3},\{u\in V_{r-2}: u\ \text{is $i$-relevant}\},\sigma^{(i)}(P^{***})$.
Thus, the set system $(P^{***}, \{\bigcup_{i\in[c]} S^{(i)}(v)\}_{v\in V_1})$ has VC dimension $O(d_{r-1})$, which is strictly less than $|P^{***}|$ by setting $d_r=Cd_{r-1}$ for a sufficiently large absolute constant $C$,
since $|P^{***}|=\Omega(|P|)=\Omega(d_r)$.
So, there exists a subset of $P^{***}$ that does not appear in $\{\bigcup_{i\in[c]} S^{(i)}(v)\}_{v\in V_1}$, and thus does not appear in $\{S(v)\cap P\}_{v\in V_1}$ by Observation~\ref{obs3}.  The recurrence solves to $d_r=O(C^r)$. This concludes the proof of \Cref{thm:dominanceUB}.

\paragraph{From dominance to unit cube graphs}
For unit cube graphs, associate every unit cube with its center and consider a unit grid.
A shattered set $P$ lies in some $r$-neighborhood and meets $O((r+1)^3)$ grid cells, and there are $2^{O(r)}$ sequences of walks through cells with at most $r$ steps ending at a cell containing a point of $P$.
Each sequence defines a generalized dominance problem, whose corresponding set system has VC dimension $2^{O(r)}$ by \Cref{thm:dominanceUB}.
The intersection of each $r$-neighborhood with $P$ is a union of ranges from these set systems. By a standard application of Sauer's lemma~\cite{Sauer1972-ci}, this bounds the VC dimension by $2^{O(r)}$.
Since $P$ is shattered, $|P|\le 2^{O(r)}$, so we conclude the following.

\begin{theorem}
The VC dimension of $r$-neighborhoods in unit cube graphs is at most $2^{O(r)}$.
\end{theorem}

\section{Lower Bound on the VC-Dimension of 3D Unit-Cube Graphs}

\subsection{Main Design Idea}
Let $L$ be a parameter and set $d=2^{L}$ and $R_L=8L+2$. We first construct a graph whose $R_L$-neighborhoods shatter
$X = \{x_1, x_2, \dots, x_d\}$. For every nonempty subset $A\subseteq X$, we will construct a vertex $z_A$ whose $R_L$-neighborhood satisfies $N^{R_L}[z_A]\cap X = A$.

The overall structure is a \EMPH{layered graph} with vertices embedded in 3D.  The layers are labeled $0$ to $R_L$. The vertices at layer $0$ consist of $Z=\{z_A | A\subseteq X, A\neq \emptyset\}$, $|Z|=2^d-1$. The vertices at layer $R_L$ are the vertices of $X$. Each vertex $x_i\in A$ (in the last layer) is connected to vertex $z_A$ (on layer $0$) via a path of length $R_L$, using exactly one vertex in each layer. All the middle vertices on this path are labeled by the pair $(A, i)$ and differentiated from each other by the layer label.
We call the \EMPH{tuple $(A, i)$, with $x_i\in A$}, a \EMPH{thread} and define \EMPH{$\mathcal{I} = \{(A, i) \mid A \subseteq X, \, x_i \in A\}$} as the set of \EMPH{threads}. Denote \EMPH{$N:=|\mathcal I|=d2^{d-1}$}. Each middle layer has exactly $N$ vertices.
All edges connect vertices within the same layer or between adjacent layers. Consequently, a path of length at most $R_L$ from layer $0$ to layer $R_L$ must advance one layer at every step and follow a single thread through the intermediate layers.
These layers (from $1$ to $R_L-1$) are called \EMPH{thread layers}.

\begin{figure}[h]
\centering\includegraphics[width=0.5\linewidth]{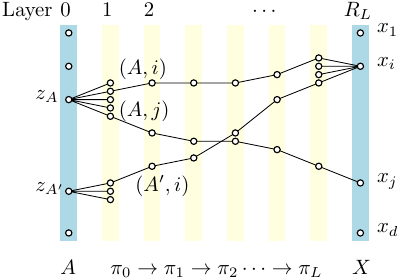}
\caption{Layered graph: paths of length $R_L$ connect $z_A$ with each vertex $x_i\in A$.}
\label{fig:layer}
\end{figure}

The vertices of layer $1$ are arranged in a permutation $\pi_0$ such that all the threads of the same \emph{first} coordinate $A$ form a consecutive block. The order of these blocks and the order of threads within each block are arbitrary. We position the vertex $z_A$ such that $z_A$ is adjacent to all the threads $(A, i)$ and no other vertices on the first layer.
Symmetrically, the vertices of layer $R_L-1$ are arranged in a permutation $\pi_L$ such that all the threads of the same \emph{second} coordinate $i$ form a consecutive block. We arrange the positions of the vertices in $X$ such that $x_i$ is adjacent to all the threads $(A, i)$ and no other vertices in layer $R_L-1$. See~\Cref{fig:layer} for an example.

All the other middle layers serve to realize a path connecting $z_A$ and $x_i$, for each $A\subseteq X$ and each $x_i\in A$, by vertices of the same thread $(A, i)$. In order to do that, we will construct unit cubes that gradually transform a permutation $\pi_0$ (for layer $1$) to a permutation $\pi_L$ (for layer $R_L-1$).  This process transitions through a sequence of permutations:
\[
\pi_0 \to \pi_1 \to \dots \to \pi_L \]

We represent each index $i \in [d]$ by the $L$-bit binary expansion (from $00\dots0$ for $i=1$ to $11\dots1$ for $i=d$). Guided by the last bit of $i$, we move $\pi_0$ to $\pi_1$ -- all threads $(A, i)$ with the last bit of $i$ as zero are placed in front, and all threads $(A, i)$ with the last bit of $i$ as one are placed later. Apart from this ``sorting'' using the last bit of $i$, the relative order of the threads among elements with the same bit value does not change.
Similarly, we use the second-to-last bit of $i$ to `sort' permutation $\pi_1$ to $\pi_2$, and so on. From $\pi_{L-1}$ to $\pi_L$, we sort by the most significant bit of $i$. Therefore, in $\pi_L$, all the threads of the same $i$ are placed in one contiguous block. All the threads are sorted by the second coordinate $i$ in increasing order.

The transition from $\pi_t$ to $\pi_{t+1}$ can be realized using $9$ layers.
The last layer of one transition is identical to the first
layer of the next transition. We identify corresponding cubes
in these layers.
These constitute all the layers from label $1$ to $R_L-1=8L+1$.

In the following, we use $9$ layers of unit cubes to realize the transition from $\pi_t$ to $\pi_{t+1}$.
Then we will finish the construction by giving the coordinates of all cubes.

\subsection{Geometric Realization of Permutation Sorting}\label{sec:onelayer}

We describe this construction in a generic way. Let $\mathcal O$ be a finite set of objects,
called \EMPH{threads}. Suppose $\pi$ is a total order of $\mathcal O$,
and every thread $v$ has a color $c(v)\in \{0, 1\}$.
We obtain another total order $\pi'$ from $\pi$ by moving all color-$0$ threads before all color-$1$ threads, and the relative order within either color is unchanged.

Now we construct an axis-parallel unit-cube graph. The graph has $9$ layers, numbered $0, 1, \cdots, 8$, and uses one cube for each thread in each layer. Let $O_0,\ldots,O_8\in\mathbb{R}^3$ be \EMPH{layer origins} whose successive differences are
\begin{equation}
\renewcommand{\arraystretch}{1.15}
\begin{array}{c|cccccccc}
 j & 1 & 2 & 3 & 4 & 5 & 6 & 7 & 8\\ \hline
 O_j-O_{j-1} &(1,1,0)&(1,1,0)&(1,1,0)&(0,1,1)&(1,1,0)&(1,0,1)&(1,1,0)&(1,1,0).
\end{array}
\label{eq:steps}
\end{equation}
In layer $j$, the cube corresponding to thread $v$ is centered at
\[
 p_j(v)=O_j+q_j(v),
\]
where $q_j(v)$ is the offset from the layer origin $O_j$ for thread $v$, defined below.

Fix a constant $0<\rho<\frac{1}{10}.$
For each $v\in \mathcal O$, define $a_v$ and $b_v$ in $(0,\rho)$ such that
$\{a_v\}$ form an increasing order for elements following the ordering $\pi$, and $\{b_v\}$ form an increasing order for elements following the ordering $\pi'$. Specifically,
\begin{align*}
 a_v<a_w &\quad\Longleftrightarrow\quad v<_{\pi}w,\\
 b_v<b_w &\quad\Longleftrightarrow\quad v<_{\pi'}w.
\end{align*}
If $v, w$ have the same color, their relative ordering in $\pi$ and $\pi'$ is unchanged. Thus,
\begin{equation}
 a_v<a_w\quad\Longleftrightarrow\quad b_v<b_w.
 \label{eq:stable}
\end{equation}
Define $\lambda_0=-3/2$ and $\lambda_1=3/2$. Further, for an object $v$, define
$\lambda_v=\lambda_{c(v)}$.

We are now ready to define the offset vector $q_j(v)$.

\begin{alignat}{3}
q_0(v)&=(a_v,-a_v,0),
&\quad q_1(v)&=(a_v,-a_v,\lambda_v/2),
&\quad q_2(v)&=(a_v,-a_v,\lambda_v), \notag\\
q_3(v)&=(a_v,-a_v,\lambda_v+a_v),
&\quad q_4(v)&=(b_v,-a_v,\lambda_v+a_v),
&\quad q_5(v)&=(b_v,-a_v,\lambda_v-b_v), \notag  \\
q_6(v)&=(b_v,-b_v,\lambda_v-b_v),
&\quad q_7(v)&=(b_v,-b_v,\lambda_v/2),
&\quad q_8(v)&=(b_v,-b_v,0).
\label{eq:offsets}
\end{alignat}

First, we show that a cube $v$ in layer $j$ intersects only the cube in layer $j+1$ if they are on the same thread.
\begin{lemma}\label{lem:thread}
For $0\le j<8$, a cube centered at $p_j(v)$ in layer $j$ intersects a cube centered at $p_{j+1}(w)$
in layer $j+1$ if and only if $v=w$.
\end{lemma}
\begin{proof}
We check the relative coordinates of cube centers $p_j(v)$ and $p_{j+1}(w)$ with respect to $O_j$: these are $q_j(v)$ and $q_{j+1}(w)+O_{j+1}-O_j$, respectively. For the two cubes to intersect, the absolute differences in all three coordinates must be at most $1$.
\begin{itemize}
\item \emph{$j=0$.} The relative coordinates of $p_0(v)$ and $p_1(w)$ with respect to $O_0$ are $(a_v, -a_v, 0)$ and $(1+a_w, 1-a_w, \lambda_w/2)$. For the two cubes to intersect, we need $a_w-a_v\leq 0$, $a_v-a_w\leq 0$ (which are forced by coordinates $x$ and $y$) and $|\lambda_w/2|\leq 1$ (which is always true for coordinate $z$). Thus, it must be $a_v=a_w$, implying $v=w$. %
\item \emph{$j=1$.} The relative coordinates of $p_1(v)$ and $p_2(w)$ with respect to $O_1$ are $(a_v, -a_v, \lambda_v/2)$ and $(1+a_w, 1-a_w, \lambda_w)$. This case is almost the same as $j=0$, except that $v$ and $w$ must have the same color so that the absolute difference in the $z$ coordinate is at most $1$. However, since $v=w$ is determined by the $ x$ and $y$ coordinates, they must have the same color.
\item \emph{$j=2$.} This case is almost the same as the case of $j=1$.
\item \emph{$j=3$.} The relative coordinates of $p_3(v)$ and $p_4(w)$ with respect to $O_3$ are $(a_v, -a_v, \lambda_v+a_v)$ and $(b_w, 1-a_w, 1+\lambda_w+a_w)$. Thus we need $|b_w-a_v|\leq 1$ (which is always true), $a_v-a_w\leq 0$, and
$|1+\lambda_w-\lambda_v+a_w-a_v|\leq 1$. The last condition forces
$v$ and $w$ to have the same color and $a_w\leq a_v$. Altogether this means $a_w=a_v$ and $w=v$.
\item \emph{$j=4$.} The relative coordinates of $p_4(v)$ and $p_5(w)$ with respect to $O_4$ are $(b_v, -a_v, \lambda_v+a_v)$ and $(1+b_w, 1-a_w, \lambda_w-b_w)$. For the two cubes to intersect, $b_w-b_v\leq 0$, $a_v-a_w\leq 0$, and $v,w$ have the same color. Notice that when $v, w$ have the same color, the ordering of $a, b$ should be the same. Thus, it must be $b_w=b_v$ and $a_v=a_w$. That is, $v=w$.
\item \emph{$j=5$.} This case is almost the same as $j=3$.
\item \emph{$j=6$.} This case is almost the same as $j=2$.
\item \emph{$j=7$.} This case is almost the same as $j=0$.
\end{itemize}
\begin{center}
\small
\begin{tabular}{ccl}
\toprule
transition $j\to j+1$ & conditions forced by $x,y$ & additional condition from $z$\\
\midrule
$0\to1$ & $a_w\le a_v$ and $a_v\le a_w$ & none\\
$1\to2$ & $a_w\le a_v$ and $a_v\le a_w$ & same color (redundant after $x,y$)\\
$2\to3$ & $a_w\le a_v$ and $a_v\le a_w$ & same color (redundant after $x,y$)\\
$3\to4$ & $a_v\le a_w$ & same color and $a_w\le a_v$\\
$4\to5$ & $b_w\le b_v$ and $a_v\le a_w$ & same color\\
$5\to6$ & $b_w\le b_v$ & same color and $b_v\le b_w$\\
$6\to7$ & $b_w\le b_v$ and $b_v\le b_w$ & same color (redundant after $x,y$)\\
$7\to8$ & $b_w\le b_v$ and $b_v\le b_w$ & none\\
\bottomrule
\end{tabular}
\end{center}
In summary, the conditions listed above must hold; they ensure that $v=w$ if and only if the two cubes intersect.
\end{proof}

Next, we show that cubes that are not in the same layer nor in adjacent layers do not intersect. Therefore, the minimum number of hops to go from layer $i$ to layer $j>i$ is at least $j-i$.  To show that we need to consider $i, j$ at any of the $R_L+1$ layers. Define the \EMPH{support} of a vector as the set of nonzero coordinates.
\begin{lemma}\label{lem:noskip}
Consider a sequence of layers with origins at $O_0,O_1,\ldots,O_m$ such that every step $O_j-O_{j-1}$ has coordinates in $\{0,1\}$, and the supports of every two successive steps have a common coordinate in $\{x,y\}$. Suppose also that the $x$- and $y$-offsets of every cube center from its layer origin have absolute value at most $\rho<1/2$. Then, cubes in layers whose indices differ by at least two do not
intersect.
\end{lemma}
\begin{proof}
Take layers $s$ and $t\ge s+2$. In the first two layers after layer
$s$, the origin increment as shown in~\Cref{eq:steps} shares some coordinate $h\in\{x,y\}$. The origin increases by one in
coordinate $h$ in each of those two steps, and all later increments are
nonnegative. Hence
\[
 (O_t-O_s)_h\ge 2.
\]
The coordinates of the cubes have additional offsets but the two centers still differ by
at least $2-2\rho>1$ in coordinate $h$. Their unit cubes are therefore
disjoint.
\end{proof}

\subsection{Final Construction}

We are ready to wrap up the final construction.

\paragraph{Layers $1$ to $R_L-1$: thread layers.}
Recall $N=|\mathcal I|$.
For $0\le t\le L$ and a thread $v\in \mathcal I$, define \EMPH{$\rank_t(v)$}$\in [N]$ to be the rank of $v$ in permutation $\pi_t$.
Define a weighted rank of $v$ to be
\begin{equation}
 q_t(v)=\frac{\rho}{4}+\frac{\rho}{2}\cdot \frac{\rank_t(v)}{N+1}.
 \label{eq:ranks}
\end{equation}
For each fixed $t$, the values $q_t(v)$, $v\in \mathcal I$, are pairwise distinct
and belong to $(\rho/4,3\rho/4)$. For the $t$-th binary digit, apply the geometric realization in~\Cref{sec:onelayer} to create a block of $9$ layers with
\[
 a_v=q_t(v),\qquad b_v=q_{t+1}(v),
\]
and color equal to digit $t$ of $i-1$. Translate the cubes so that the
last layer of block $t$ is the first layer of the next block $t+1$. Notice that the offset of the last layer for block $t$ is $(q_{t+1}(v),-q_{t+1}(v),0)$, matching exactly the offset of the first layer of the next block.

We have now built $8L+1$ layers. Their first layer has one cube centered at
$ O+(q_0(v),-q_0(v),0)$
for each thread $v\in \mathcal I$ (with $O$ as the origin of the first layer), and their last layer has a cube centered at
$ O'+(q_L(v),-q_L(v),0)$ (with $O'$ as the origin of the last layer).
By Lemma~\ref{lem:thread}, every edge that goes from one layer to the next remains
on the same thread.

\paragraph{Layer $0$: for $\{z_A\}$.} We attach one layer, labeled 0, before all thread layers. Because the
threads with the same set $A$ form a consecutive block in $\pi_0$, for each nonempty
$A\subseteq X$ there is a closed interval
$I_A=[\ell_A,r_A]\subset(0,\rho)$
that contains exactly the numbers $q_0(A,i)$ with $x_i\in A$ and contains
no other $q_0$-rank. Such intervals exist because all ranks are distinct
and lie in $(\rho/4,3\rho/4)$.

Let $O$ be the origin of layer $1$. Define the origin of layer $0$ to be $O_0=O-(1,1,1)$. Place a cube $z_A$ in layer $0$ at offset
$ (r_A,-\ell_A,0)$
from $O_0$. Its coordinate difference to the cube of a
thread $v$ at layer $1$ is
$ (1+q_0(v)-r_A,\ 1-q_0(v)+\ell_A,\ 1)$.
Since every displayed perturbation has absolute value less than $\rho$,
the two cubes intersect precisely when
$\ell_A\le q_0(v)\le r_A$. Thus:

\begin{equation}
\text{$z_A$ is adjacent to the cube of thread $(B,i)$ on layer $1$}
\quad\Longleftrightarrow\quad B=A\text{ and }x_i\in A.
\label{eq:first-selector}
\end{equation}

\paragraph{Layer $R_L$: for $X$.} We attach a layer for $X$, labeled $R_L$, after all the thread layers in the symmetric way.
For each $i\in[d]$, choose an interval
$ J_i=[\ell_i,r_i]\subset(0,\rho)$
containing exactly the final ranks $q_L(A,i)$ as $A$ ranges over the subsets
containing $x_i$. Suppose the last thread layer has origin $O'$. Define the origin of the layer $R_L$ as $O'+(1,1,1)$ and put a cube for $x_i$ centered at offset
$(\ell_i,-r_i,0).$
The coordinate difference from the center of a cube for $v$ to $x_i$ is
$(1+\ell_i-q_L(v),\ 1-r_i+q_L(v),\ 1).$
It follows that
\begin{equation}
\text{the cube of $(A,j)$ at layer $R_L-1$ is adjacent to $x_i$}
\quad\Longleftrightarrow\quad j=i.
\label{eq:last-selector}
\end{equation}

Now we can verify that Lemma~\ref{lem:noskip} applies for the entire graph of $R_L+1$ layers. More explicitly, every path of length at most $R_L$ from layer $0$ to layer $R_L$ has exactly
$R_L$ edges and increases the layer index at every edge. In particular,
such a path can use neither a same-layer edge nor a backward edge.
This means  $\dist_G(z_A,x_i)=R_L\Longleftrightarrow x_i\in A$.
Finally, for the empty set, add one cube $z_\varnothing$ sufficiently far from the
finite construction that it is an isolated vertex. This is permitted because
unit-cube graphs are not required to be connected.
This now concludes the proof.

\begin{theorem}
For any integer $r=8L+2$ for $L\ge 1$,
there exists a geometric intersection graph of unit cubes with $r$-neighborhoods with VC dimension at least
$2^{(r-2)/8}$.
\end{theorem}

\section{Improved Algorithm for Diameter 3 for Unit Cubes}

Let $S,P,Q,T$ be 4 point sets in $\R^3$ of size $O(n)$, with
$S\subset (0,1)^3$ (say).
For each $(s,t)\in S\times T$, we define \EMPH{$\delta(s,t)=3$} iff there exists $(p,q)\in P\times Q$ such that
$\|s-p\|_\infty,\|p-q\|_\infty,\|q-t\|_\infty\le 1$. In this section, we show the following lemma.

\begin{lemma}\label{lm:diam3-4set} Given (not necessarily disjoint) four point sets in $S,P,Q,T$ where $S\subset (0,1)^3$, we can decide  for each $s\in S$, whether there exists $t\in T$ with $\delta(s,t)\neq 3$ in $\OO(n^{7/4})$ total time.
\end{lemma}

We briefly argue that \Cref{lm:diam3-4set} implies \Cref{thm:diam3} restated below.

\UnitCubeDiameterThree*
\begin{proof}
     Let $V\subseteq \reals^3$ be the centers of the input unit cubes. Observe that $V$ lies in an axis-aligned box of side length at most $3$; otherwise, the diameter of $G$ will be more than $3$. Then the box can be divided into $O(1)$ unit cube cells. For each cube cell $\gamma$, let $S = V\cap \gamma$ and set $P=Q=T=V$, and apply \Cref{lm:diam3-4set} (after a translation to ensure that $S\subseteq (0,1)^3$).  Then  $\delta(s,t) = 3$ holds exactly when the graph distance
between $s$ and $t$ is at most $3$. Thus, by applying  \Cref{lm:diam3-4set} to $O(1)$ different choices of the cell $\gamma$, we obtain \Cref{thm:diam3}.
\end{proof}

Herein, we focus on proving \Cref{lm:diam3-4set}. For a point $o$, we denote by \EMPH{$o\mod 1$} the point $\Tilde{o}$ whose coordinates are the fractional parts of the coordinates of $o$. For a point set $O$, we write \EMPH{($O\mod 1$)} to denote the set $\{\Tilde{o}: o\in O\}$.

We build a $g\times g\times g$ non-uniform axis-aligned grid over $[0,1)^3$, where there are $O(n/g)$ points of $(P\cup Q\mod 1)$, between any two consecutive parallel grid planes. This can be done by considering each dimension, and then placing hyperplanes perpendicular to the dimension such that there are  $O(n/g)$ points between two consecutive hyperplanes.

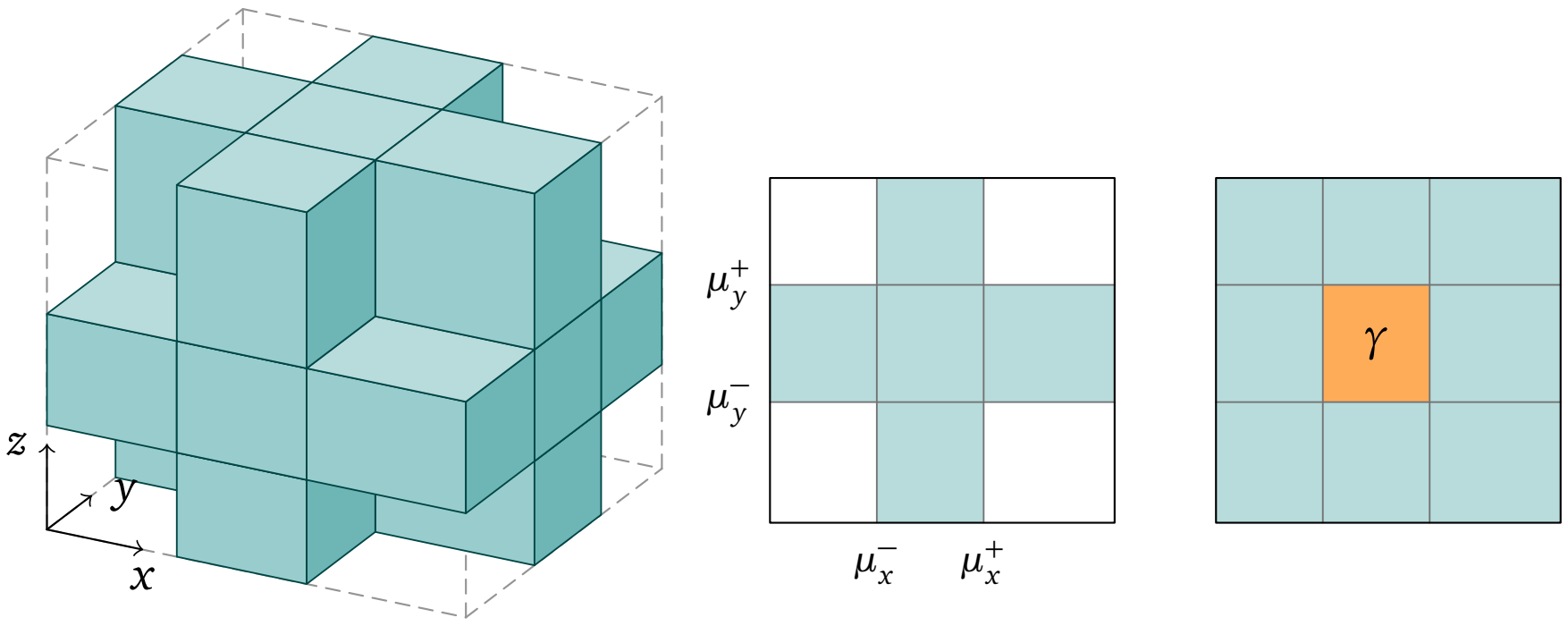
\begin{figure}[!htb]
\centering
\begin{tikzpicture}[font=\small, line join=round, line cap=round]
  \def\xlo{.31}\def\xhi{.62}
  \def\ylo{.35}\def\yhi{.69}
  \def\zlo{.28}\def\zhi{.58}

  \colorlet{shadowfill}{teal!28}
  \colorlet{cellfill}{orange!65}
  \tikzset{
    edge/.style={draw=teal!55!black, line width=.35pt},
    guide/.style={draw=black!42, densely dashed, line width=.4pt},
    gridline/.style={draw=black!55, line width=.35pt}
  }

  \begin{scope}[x={(3.1cm,-.65cm)}, y={(1.45cm,1.1cm)}, z={(0cm,2.75cm)}]
    \foreach \i in {0,1}{
      \foreach \j in {0,1}{
        \draw[guide] (0,\i,\j) -- (1,\i,\j);
        \draw[guide] (\i,0,\j) -- (\i,1,\j);
        \draw[guide] (\i,\j,0) -- (\i,\j,1);
      }
    }

    \foreach \za/\zb/\k in {0/\zlo/0,\zlo/\zhi/1,\zhi/1/2}{
      \foreach \ya/\yb/\j in {\yhi/1/2,\ylo/\yhi/1,0/\ylo/0}{
        \foreach \xa/\xb/\i in {0/\xlo/0,\xlo/\xhi/1,\xhi/1/2}{
          \pgfmathtruncatemacro{\keep}{(\i==1) || (\j==1) || (\k==1)}
          \ifnum\keep=1
            \path[edge,fill=teal!40]
              (\xa,\ya,\za) -- (\xb,\ya,\za) --
              (\xb,\ya,\zb) -- (\xa,\ya,\zb) -- cycle;
            \path[edge,fill=teal!57]
              (\xb,\ya,\za) -- (\xb,\yb,\za) --
              (\xb,\yb,\zb) -- (\xb,\ya,\zb) -- cycle;
            \path[edge,fill=shadowfill]
              (\xa,\ya,\zb) -- (\xb,\ya,\zb) --
              (\xb,\yb,\zb) -- (\xa,\yb,\zb) -- cycle;
          \fi
        }
      }
    }

    \draw[->] (0,0,0) -- (.23,0,0) node[below] {$x$};
    \draw[->] (0,0,0) -- (0,.23,0) node[right] {$y$};
    \draw[->] (0,0,0) -- (0,0,.23) node[left]  {$z$};
  \end{scope}

  \foreach \offset/\middle in {5.35/0,8.65/1}{
    \begin{scope}[shift={(\offset cm,.05cm)}, x=2.55cm, y=2.55cm]
      \ifnum\middle=1
        \fill[shadowfill] (0,0) rectangle (1,1);
        \fill[cellfill] (\xlo,\ylo) rectangle (\xhi,\yhi);
      \else
        \fill[shadowfill] (\xlo,0) rectangle (\xhi,1);
        \fill[shadowfill] (0,\ylo) rectangle (1,\yhi);
      \fi

      \foreach \u in {\xlo,\xhi}
        \draw[gridline] (\u,0) -- (\u,1);
      \foreach \v in {\ylo,\yhi}
        \draw[gridline] (0,\v) -- (1,\v);
      \draw (0,0) rectangle (1,1);

      \ifnum\middle=1
        \node at ({(\xlo+\xhi)/2},{(\ylo+\yhi)/2}) {$\gamma$};
      \else
        \foreach \u/\lab in {\xlo/-,\xhi/+}
          \node[below,font=\scriptsize] at (\u,0) {$\mu_x^{\lab}$};
        \foreach \v/\lab in {\ylo/-,\yhi/+}
          \node[left,font=\scriptsize] at (0,\v) {$\mu_y^{\lab}$};
      \fi
    \end{scope}
  }

  \node at (2.25,-1.07)  {(a) Clipped shadow};
  \node at (6.625,-1.07) {(b) $z\notin[\mu_z^-,\mu_z^+]$};
  \node at (9.925,-1.07) {(c) $z\in[\mu_z^-,\mu_z^+]$};
\end{tikzpicture}
\caption{The shadow of an interior grid cell $\gamma$, clipped to $[0,1)^3$.
Outside the $z$-interval of $\gamma$, the $x$- and $y$-slabs form a cross
in each horizontal slice. Inside the $z$-interval, the entire slice belongs
to the shadow. The orange rectangle is the cross-section of $\gamma$.}
\label{fig:shadow-gamma}
\end{figure}

\paragraph{Decomposing the problem.~} Now we decompose the problem of querying for each $s\in S$ a point $t\in T$ with $\delta(s,t)\neq 3$ into $O(g^3)$ subproblems.  Fix a grid cell $\gamma=[\mu_x^-,\mu_x^+]\times [\mu_y^-,\mu_y^+]\times [\mu_z^-,\mu_z^+]$; there are $O(g^3)$ such grid cells.  Let $s\in S\cap\gamma$.  The planes through the 6 faces of $\gamma$ divide $[0,1)^3$ into a collection $\CCC(\gamma)$ of 27 box cells. Let $\text{\EMPH{$\shadow(\gamma)$}} := ([\mu_x^-,\mu_x^+]\times\R^2) \cup
(\R\times[\mu_y^-,\mu_y^+]\times\R) \cup
(\R^2\times [\mu_z^-,\mu_z^+])$. See \Cref{fig:shadow-gamma}.

A pair of box cells $\tau=(\tau_P,\tau_Q)\in \CCC(\gamma)^2$ is \EMPH{good} if both $\tau_P$ and $\tau_Q$ lie inside
$\shadow(\gamma)$. Otherwise, it is  \EMPH{bad}. The total number of pairs (both good and bad) is $O(1)$. The goal of classifying pairs as good or bad is to decompose the problem into $O(1)$ simpler problems, where each query reduces to very simple geometric primitives.

First, \underline{for each bad pair} of box cells $\tau=(\tau_P,\tau_Q)\in \CCC(\gamma)^2$, we do the following.  For each pair of vectors $\alpha=(\alpha_P,\alpha_Q)\in (\{-2,\ldots,2\}^3)^2$, we define the following predicate:

\begin{equation}\label{eq:F-alpha-tau}
\begin{split}
F^{(\alpha,\tau)}_\gamma(s,t) := {}&
[\exists (p,q)\in (P\cap(\alpha_P+(0,1)^3))
\times (Q\cap(\alpha_Q+(0,1)^3)):\\
&\qquad p\bmod 1\in\tau_P,\ q\bmod 1\in\tau_Q,\
\|s-p\|_\infty,\|p-q\|_\infty,\|q-t\|_\infty\le 1].
\end{split}
\end{equation}
The set $P\cap(\alpha_P+(0,1)^3)$ consists of the points of $P$
in the unit cube translated by $\alpha_P$; similarly for
$Q\cap(\alpha_Q+(0,1)^3)$.
Thus, $F^{(\alpha,\tau)}_\gamma(s,t)=\textsc{True}$ if and only if
there is a three-edge path $s\to p\to q\to t$ in the intersection
graph, where
\[
p\in P\cap(\alpha_P+(0,1)^3),\qquad
q\in Q\cap(\alpha_Q+(0,1)^3),
\]
and the fractional parts of $p$ and $q$ belong to $\tau_P$ and
$\tau_Q$, respectively. Note that there are only $O(1)$ vectors $\alpha$ and hence the set $\{F^{(\alpha,\tau)}_\gamma(s,t) \}_{\alpha \in  (\{-2,\ldots,2\}^3)^2}$ only has $O(1)$ predicates.

The key property of the predicate $F^{(\alpha,\tau)}_\gamma(s,t)$ is that we can decide the truth of the predicate in $O(1)$ time, after $\Tilde{O}(n)$ preprocessing time, as formalized in the following lemma.

\begin{lemma}\label{lm:F-predicate}
    We can compute two mappings   $\phi^{(\alpha,\tau)}_\gamma: S\cap \gamma\rightarrow\R$ and $\psi^{(\alpha,\tau)}_\gamma: T\rightarrow\R$ in $\OO(n)$ time, such that $F^{(\alpha,\tau)}_\gamma(s,t) = [\phi^{(\alpha,\tau)}_\gamma(s) \le \psi^{(\alpha,\tau)}_\gamma(t)]$, which can be computed in $O(1)$ time.
\end{lemma}

The proof of \Cref{lm:F-predicate} is similar to the proof of Lemma 4.11 in~\cite{3dpaper}, which we will give in \Cref{subsec:proof-F-predicate} for completeness.

Second, we take care of all the good pairs of box cells via the following predicate:

\begin{equation}\label{eq:F-st}
\begin{split}
F^*_\gamma(s,t) := {}&
[\exists (p,q)\in P\times Q:\\
&\qquad p\bmod 1, q\bmod 1\in\shadow(\gamma),\
\|s-p\|_\infty,\|p-q\|_\infty,\|q-t\|_\infty\le 1].
\end{split}
\end{equation}

Let $N^*_1(s) = \{p\in P: p\bmod 1\in\shadow(\gamma),\ p\in B_\infty(s,1)\}$ and $N^*_2(s) = \{q\in Q: q\bmod 1\in\shadow(\gamma),\ q\in\bigcup_{p\in N^*_1(s)} B_\infty(p,1)\}$. Let:
\begin{equation}\label{eq:Zs}
    Z(s)\ :=\ \bigcup_{q\in N^*_2(s)} B_\infty(q,1),
\end{equation}

\begin{claim}\label{clm:F-st} $F^*_\gamma(s,t) = [t\in Z(s)]$. Furthermore, $Z(s)$  can be computed in $\OO(n/g)$ time.
\end{claim}
\begin{proof}
    Observe that by construction, there are only $O(n/g)$ points in $\shadow(\gamma)$. Thus, both $N^*_1(s)$ and $N^*_2(s)$  can be computed in $\OO(n/g)$ time. Thus, $ Z(s)$ can also be computed in the same time.
\end{proof}
Observe that $Z(s)$ is a union of $O(n/g)$ axis-aligned unit cubes in 3D and has $O(n/g)$ complexity. Next, we prove \Cref{thm:diam3}.

\begin{proof}[Proof of \Cref{lm:diam3-4set}] Observe that  $\delta(s,t)=3$ iff $F^*_\gamma(s,t)\vee \bigvee_{\alpha,\text{bad }\tau} F^{(\alpha,\tau)}_\gamma(s,t)$.

Now, $\exists t\in T$ with $\delta(s,t)\neq 3$ iff
$\exists t\in T$ in the complement of $Z(s)$ such that
$\psi^{(\alpha,\tau)}_\gamma(t) < \phi^{(\alpha,\tau)}_\gamma(s)$ for all $\alpha$ and all bad $\tau$, where these mappings are from \Cref{lm:F-predicate}. Since the complement of $Z(s)$ can be decomposed into $O(n/g)$ axis-aligned boxes in 3D, in the following, we show that the condition can be tested by orthogonal range searching in a (large) constant dimension in $\OO(n/g)$ time per point $s\in S\cap \gamma$.

For a fixed $\gamma$, observe that the two sets $\{\psi^{(\alpha,\tau)}_\gamma\}_{\alpha, \text{bad~} \tau}$ and $\{\phi^{(\alpha,\tau)}_\gamma\}_{\alpha, \text{bad~} \tau}$ have only \EMPH{$k = O(1)$} different functions each. We re-index all these functions so that they are $\{\psi_1,\ldots, \psi_k\}$ and $\{\phi_1,\ldots, \phi_k\}$ such that
\begin{quote}
    $\delta(s,t)\neq 3$ iff
$\exists t\in T$ in the complement of $Z(s)$ such that
$\psi_i(t) < \phi_i(s)$ for all $1\leq i \leq k$
\end{quote}

For each point $t\in T$, we lift it to $\hat{t} = (t_x,t_y,t_z, \psi_1(t),\psi_2(t),\ldots, \psi_k(t))\in \reals^{k+3}$. Let \EMPH{$\hat{T} = \{\hat{t}: t\in T\}$}. We construct a static orthogonal range-emptiness data structure $\cD$ for $\hat{T}$ that has preprocessing time $\OO(n)$ and query time $\OO(1)$. This is possible because the dimension is $k+3 = O(1)$.

Now for each point $s\in S$, let $\{B_{j} \coloneqq I_{j,x}\times I_{j,y}\times I_{j,z}\}_{j=1}^{O(n/g)}$ be the boxes whose union is the complement of $Z(s)$. For each box $B_j$, form a range $R_j(s) = I_{j,x}\times I_{j,y}\times I_{j,z} \times \prod_{i=1}^{k}(-\infty, \phi_i(s))$ and query $\cD$ to check if $\hat{T}\cap R_j(s) \not= \varnothing$ in $\OO(1)$ time per box $B_j$. If there exists $j$ such that $\hat{T}\cap R_j(s) \not= \varnothing$, then we can conclude that $\delta(s,t)\neq 3$. The total query time per point $s$ is $\OO(n/g)$ since we have $O(n/g)$ boxes.

In summary, per grid cell $\gamma$, the total time is $\OO(n + |S\cap\gamma|\cdot n/g)$. The overall run time over all $O(g^3)$ grid cells is $\OO(g^3n + n^2/g)$, which is $\OO(n^{7/4})$ by setting $g=n^{1/4}$.
\end{proof}

\section*{Acknowledgments}
The authors thank Hsien-Chih Chang and S\'andor Kisfaludi-Bak for their contributions to the early discussions of this work. In particular, the authors thank Hsien-Chih Chang for obtaining initial upper and lower bounds on the VC dimension with the assistance of ChatGPT.

\bibliographystyle{alphaurl}
\bibliography{refs}

\newcommand{\etalchar}[1]{$^{#1}$}
\begin{thebibliography}{CCG{\etalchar{+}}26b}

\bibitem[AVW26]{AW26}
Josh Alman and Virginia Vassilevska~Williams.
\newblock Truly subquadratic {3SUM} and truly subcubic {APSP} via triangles in
  sparse lopsided graphs, 2026.
\newblock URL: \url{https://arxiv.org/abs/2610.06783}, \href
  {https://arxiv.org/abs/2610.06783} {\path{arXiv:2610.06783}}.

\bibitem[BKK{\etalchar{+}}22]{Bringmann2022-me}
Karl Bringmann, S{\'a}ndor {Kisfaludi-Bak}, Marvin K{\"u}nnemann, Andr{\'e}
  Nusser, and Zahra Parsaeian.
\newblock Towards sub-quadratic diameter computation in geometric intersection
  graphs.
\newblock In {\em 38th International Symposium on Computational Geometry
  (SoCG)}, pages 21:1--21:16, 2022.

\bibitem[CCG{\etalchar{+}}25]{ChanCGKLZ25}
Timothy~M. Chan, Hsien-Chih Chang, Jie Gao, Sándor Kisfaludi-Bak, Hung Le, and
  Da~Wei Zheng.
\newblock Truly subquadratic time algorithms for diameter and related problems
  in graphs of bounded {VC}-dimension.
\newblock In {\em 66th Annual IEEE Symposium on Foundations of Computer Science
  (FOCS)}, pages 2728--2765, 2025.
\newblock URL: \url{https://arxiv.org/abs/2510.16346}.

\bibitem[CCG{\etalchar{+}}26a]{3dpaper}
Timothy~M. Chan, Hsien-Chih Chang, Jie Gao, S{\'a}ndor Kisfaludi-Bak, Hung Le,
  and Da~Wei Zheng.
\newblock Charting the diameter computation landscape of intersection graphs in
  {3D} and above.
\newblock In {\em 42nd International Symposium on Computational Geometry (SoCG
  2026)}, volume 367 of {\em Leibniz International Proceedings in Informatics},
  pages 29:1--29:15. Schloss Dagstuhl--Leibniz-Zentrum f{\"u}r Informatik,
  2026.
\newblock See full version at
  \href{https://arxiv.org/abs/2603.21790}{https://arxiv.org/abs/2603.21790}.
\newblock \href {https://doi.org/10.4230/LIPIcs.SoCG.2026.29}
  {\path{doi:10.4230/LIPIcs.SoCG.2026.29}}.

\bibitem[CCG{\etalchar{+}}26b]{CCGKLZ26}
Timothy~M. Chan, Hsien-Chih Chang, Jie Gao, S{\'a}ndor Kisfaludi-Bak, Hung Le,
  and Da~Wei Zheng.
\newblock Charting the landscape of diameter computation on geometric
  intersection graphs in the plane.
\newblock In {\em 53rd International Colloquium on Automata, Languages, and
  Programming (ICALP 2026)}, volume 374 of {\em Leibniz International
  Proceedings in Informatics}, pages 54:1--54:22. Schloss
  Dagstuhl--Leibniz-Zentrum f{\"u}r Informatik, 2026.
\newblock \href {https://doi.org/10.4230/LIPIcs.ICALP.2026.54}
  {\path{doi:10.4230/LIPIcs.ICALP.2026.54}}.

\bibitem[CGL24]{CGL24}
Hsien-Chih Chang, Jie Gao, and Hung Le.
\newblock Computing diameter+2 in truly-subquadratic time for unit-disk graphs.
\newblock In {\em 40th International Symposium on Computational Geometry
  (SoCG)}, pages 38:1--38:14, 2024.
\newblock Arxiv version \url{https://arxiv.org/abs/2401.12881}.
\newblock \href {https://doi.org/10.4230/LIPIcs.SoCG.2024.38}
  {\path{doi:10.4230/LIPIcs.SoCG.2024.38}}.

\bibitem[Cha12]{Chan12}
Timothy~M. Chan.
\newblock Conflict-free coloring of points with respect to rectangles and
  approximation algorithms for discrete independent set.
\newblock In Tamal~K. Dey and Sue Whitesides, editors, {\em Proceedings of the
  28th {ACM} Symposium on Computational Geometry, Chapel Hill, NC, USA, June
  17-20, 2012}, pages 293--302. {ACM}, 2012.
\newblock \href {https://doi.org/10.1145/2261250.2261293}
  {\path{doi:10.1145/2261250.2261293}}.

\bibitem[CS89]{ClarksonS89}
Kenneth~L. Clarkson and Peter~W. Shor.
\newblock Application of random sampling in computational geometry, {II}.
\newblock {\em Discret. Comput. Geom.}, 4:387--421, 1989.
\newblock \href {https://doi.org/10.1007/BF02187740}
  {\path{doi:10.1007/BF02187740}}.

\bibitem[DKP24]{duraj2023better}
Lech Duraj, Filip Konieczny, and Krzysztof Pot{\k e}pa.
\newblock Better diameter algorithms for bounded {VC}-dimension graphs and
  geometric intersection graphs.
\newblock In {\em 32nd Annual European Symposium on Algorithms (ESA)}, volume
  308, pages 51:1--51:18, 2024.

\bibitem[FK08]{FelsnerK08}
Stefan Felsner and Sarah Kappes.
\newblock Orthogonal surfaces and their {CP}-orders.
\newblock {\em Order}, 25(1):19--47, 2008.
\newblock \href {https://doi.org/10.1007/s11083-007-9075-z}
  {\path{doi:10.1007/s11083-007-9075-z}}.

\bibitem[LP19]{Li2019-li}
Jason Li and Merav Parter.
\newblock Planar diameter via metric compression.
\newblock In {\em 51st Annual ACM Symposium on Theory of Computing (STOC)},
  pages 152--163, Phoenix, AZ, USA and New York, NY, USA, 2019.

\bibitem[LW24]{le2023vc}
Hung Le and Christian {Wulff-Nilsen}.
\newblock {VC} set systems in minor-free (di)graphs and applications.
\newblock In {\em 35th Annual ACM-SIAM Symposium on Discrete Algorithms
  (SODA)}, pages 5332--5360, 2024.
\newblock \href {https://doi.org/10.1137/1.9781611977912.192}
  {\path{doi:10.1137/1.9781611977912.192}}.

\bibitem[{Ope}26]{O26ETH}
{OpenAI}.
\newblock The exponential time hypothesis is false.
\newblock Preprint, October 2026.
\newblock URL:
  \url{https://github.com/openai/math/tree/main/preprints/The-Exponential-Time-Hypothesis-is-False-October-25-2026}.

\bibitem[Sau72]{Sauer1972-ci}
N.~Sauer.
\newblock On the density of families of sets.
\newblock {\em J. Comb. Theory Ser. A.}, 13(1):145--147, 1972.
\newblock \href {https://doi.org/10.1016/0097-3165(72)90019-2}
  {\path{doi:10.1016/0097-3165(72)90019-2}}.

\bibitem[Zha26]{Z26}
Guangjian Zhang.
\newblock Fixed-radius neighbourhoods in three-dimensional unit-cube graphs,
  2026.
\newblock URL: \url{https://arxiv.org/abs/2611.06747}, \href
  {https://arxiv.org/abs/2611.06747} {\path{arXiv:2611.06747}}.

\end{thebibliography}

\appendix
\section{Proof of \texorpdfstring{\Cref{lm:F-predicate}}{the predicate lemma}}\label{subsec:proof-F-predicate}

\begin{proof}[Proof of \Cref{lm:F-predicate}] Throughout the proof, we fix $\gamma$, $\alpha$, and $\tau$, and hence we will suppress all the superscripts and subscripts of $F,\phi,\psi$ involving $\gamma$, $\alpha$, and $\tau$.  Let:
\begin{equation*}
    P'=\{p\in P\cap(\alpha_P+(0,1)^3):
                     p\bmod 1\in\tau_P\},
\qquad
Q'=\{q\in Q\cap(\alpha_Q+(0,1)^3):
                     q\bmod 1\in\tau_Q\}.
\end{equation*}
For a point $v$, let $\bar v=v\bmod 1$. Then:
\begin{equation}
    F(s,t)=
[\exists(p,q)\in P'\times Q':
 \|s-p\|_\infty\le1,\
 \|p-q\|_\infty\le1,\
 \|q-t\|_\infty\le1].
\end{equation}

First, we observe a few facts about the one-dimensional case. For any real number $a$, write $a = [a] + \Tilde{a}$ where $[a]$ is the integer part of $a$ and $\Tilde{a}$ is the fractional part.  For two real numbers $a$ and $b$, let $d = [b] - [a]$. Then:
\begin{equation}\label{eq:a-b-diff}
    |a-b|\le 1 ~\text{if and only if} \qquad d=0 \quad \text{ or} \quad (\Tilde{a}\ge \Tilde{b} \text{ and } d = 1) \quad \text{ or}\quad (\Tilde{a}\le \Tilde{b} \text{ and } d = -1)
\end{equation}

For $d\in\{-1,0,1\}$, we define:
\begin{equation}
    \sigma_d(\Tilde{a})= (-d)\cdot\Tilde{a}~,
\end{equation}
which simply flips the sign of $\Tilde{a}$ according to $-d$. (If $d = 0$, then $\sigma_d(\Tilde{a}) = 0$.) Using  $\sigma_d$, we can write \Cref{eq:a-b-diff} as:
\begin{equation}\label{eq:sigd-inequality}
    |a-b|\le1
\quad\Longleftrightarrow\quad d\in \{-1,0,1\}\quad \text{and} \quad \sigma_d(\Tilde{a})\le \sigma_d(\Tilde{b})
\end{equation}

Our proof will rely on the following observation:

\begin{quote}
    \textbf{Observation:} Let $A$ and $B$ be two sets of real numbers such that the numbers in $A$ share the same integer part, and the numbers in $B$ also share the same integer part. If there exist two disjoint intervals $I_1,I_2$ where $\Tilde{a}\in I_1$ for every $a\in A$ and $\Tilde{b}\in I_2$ for every $b\in B$, then by \Cref{eq:a-b-diff}, either $|a-b|\leq 1$ holds for every $(a,b)\in A\times B$ or $|a-b|\leq 1$ does not hold for every $(a,b)\in A\times B$.
\end{quote}

Now back to the proof of the lemma. Since $\tau$ is bad, at least one of the following holds:
\begin{enumerate}
    \item $\gamma$ and $\tau_P$ are separated along at least
          two axes;
    \item $\tau_P$ and $\tau_Q$ are separated along at least
          two axes.
\end{enumerate}
We handle each case separately.

\paragraph{Case 1: $\gamma$ and $\tau_P$ are separated along two axes.} W.l.o.g., we assume that the separating axes are $x$ and $y$.  Note that points in $P'$ share the same integer parts in each coordinate, as do points in $S$.  Since $s\in\gamma$ and $\bar p\in\tau_P$, by the observation above, each of
\begin{equation*}
    |s_x-p_x|\le1
\qquad\text{and}\qquad
|s_y-p_y|\le1
\end{equation*}
is uniformly true or uniformly false over all $(s,p)\in(S\cap\gamma)\times P'$. If either is uniformly false, then $F$ is false, and in that case, we set $\phi(s)=1$ and $\psi(t)=0$.

Otherwise, consider the remaining $z$-coordinate. Note that $S\subset (0,1)^3$ means that for every $s\in S$, $s_z = \Tilde{s}_z$ and $[s_z] = 0$. Let $d=\alpha_{P,z}$. If $|d|\geq 2$, then by \Cref{eq:a-b-diff}, $|s_z-p_z| > 1$ for every $(s,p)\in(S\cap\gamma)\times P'$ and hence  $F$ is false for all $s,t$.  Otherwise, $d\in \{-1,0,1\}$ and define two functions:

\begin{equation}\label{eq:phi-def}
    \phi(s)=\sigma_d(s_z), \qquad \lambda(p)=\sigma_d(\Tilde{p_z}).
\end{equation}
Then by \Cref{eq:sigd-inequality}:
\begin{equation*}
    \|s-p\|_\infty\le1 \quad\Longleftrightarrow\quad
\phi(s)\le \lambda(p).
\end{equation*}

Now we observe that:
\begin{equation*}
    \begin{split}
    F(s,t)
&\Longleftrightarrow
\exists q\in Q'\cap B_\infty(t,1),\
        \exists p\in P'\cap B_\infty(q,1):
        \phi(s)\le \lambda(p)\\
&\Longleftrightarrow\exists q\in Q'\cap B_\infty(t,1):
        \phi(s)\le \max_{p\in P'\cap B_\infty(q,1)}\lambda(p)\\
&\Longleftrightarrow\exists q\in Q'\cap B_\infty(t,1):
        \phi(s)\le  \gamma(q) \quad \text{(by defining \EMPH{$\gamma(q) =
\max\{\lambda(p):p\in P',\ \|p-q\|_\infty\le1\}$})}\\
& \Longleftrightarrow
        \phi(s)\le  \max_{q\in Q'\cap B_\infty(t,1)}\gamma(q) \\
& \Longleftrightarrow   \phi(s) \le \psi(t)  \quad \text{(by defining \EMPH{$\psi(t)=
\max\{\gamma(q):q\in Q',\ \|q-t\|_\infty\le1\}$})}
    \end{split}
\end{equation*}

We note that in the definition of $\gamma(q)$ above, if there is no $p\in P'$ such that $\|p-q\|_\infty\le1$, then we set $\gamma(q) = -2$. (Any value smaller than $-2$ works equally well.) The same for $\psi(t)$: if there is no $q\in Q'$ such that $\|q-t\|_\infty\le1$, we set $\psi(t)= -2$.

\paragraph{Case 2: $\tau_P$ and $\tau_Q$ are separated along two axes.} Again,~w.l.o.g., we assume that they are separated in $x$ and $y$ axes.  By the same argument as in Case 1, each of:
\begin{equation}
    \|p_x-q_x\|\le1 \qquad \text{and} \qquad \|p_y-q_y\|\le1
\end{equation}
is uniformly true or uniformly false over all $(p,q)\in P'\times Q'$. If either is uniformly false, we again set $\phi(s)=1$ and $\psi(t)=0$.

For the $z$-axis, let $d=\alpha_{Q,z}-\alpha_{P,z}$. If $|d|\geq 2$, then we know that $F(s,t)$ is always false. Otherwise,  $d\in \{-1,0,1\}$ and we define:

\begin{equation}
   \lambda(p)=\sigma_d(\Tilde{p}_z), \qquad \gamma(q)=\sigma_d(\Tilde{q_z}).
\end{equation}
Then by \Cref{eq:sigd-inequality}:
\begin{equation*}
    \|p-q\|_\infty\le1 \quad\Longleftrightarrow\quad
\lambda(p)\le \gamma(q).
\end{equation*}
Then:
\begin{equation*}
    \begin{split}
    F(s,t)
&\Longleftrightarrow
\exists p\in P'\cap B_\infty(s,1), \exists q\in Q'\cap B_\infty(t,1): \lambda(p)\leq \gamma(q)\\
&\Longleftrightarrow\exists p\in P'\cap B_\infty(s,1), \lambda(p)\leq \psi(t)  \quad \text{(by defining \EMPH{$\psi(t)= \max\{\gamma(q):q\in Q',\ \|q-t\|_\infty\le1\}$})}\\
& \Longleftrightarrow \phi(s) \leq \psi(t)  \quad \text{(by defining \EMPH{$\phi(s) = \min\{\lambda(p):p\in P',\ \|s-p\|_\infty\le1\}$})}
    \end{split}
\end{equation*}
as desired.

Every minimum or maximum used above is a weighted orthogonal range query in $\R^3$: its query region is a box $B_\infty(v,1)$.  This data structure has $\OO(n)$ space and $\OO(1)$ query time.
\end{proof}

\end{document}